\documentclass[acmtog, authorversion]{templates/acmart/acmart}

\newcommand{\status}{4}

\input{conf/packages}
\definecolor{INCOMPLETECOLOR}{RGB}{178,34,34}
\definecolor{UNDERREVISIONCOLOR}{RGB}{210,121,121}
\definecolor{FEEDBACKNEEDEDCOLOR}{RGB}{230,170,50}
\definecolor{FEEDBACKGIVENCOLOR}{RGB}{121,210,121}
\definecolor{COMPLETECOLOR}{RGB}{121,124,210}
\definecolor{LOCKEDCOLOR}{RGB}{153,102,255}

\definecolor{TODOCOLOR}{RGB}{255,0,0}
\definecolor{MONDECOLOR}{RGB}{0,0,255}
\definecolor{QICOLOR}{RGB}{118,185,0}
\definecolor{ANJULCOLOR}{RGB}{127,127,0}
\definecolor{RACHELCOLOR}{RGB}{127,0,127}
\definecolor{GUESTCOLOR}{RGB}{0,127,127}

\definecolor{WHITE}{RGB}{255,255,255}

\newcommand{\nothing}[1]{}
\newcommand{\isolated}[1]{\hfill\break#1\xspace}

\ifthenelse{\equal{\status}{0}} {                     

    \newcommandx{\monde}[2][1=]
        {\setulcolor{MONDECOLOR}{\ul{#1}}
         \isolated{\textcolor{MONDECOLOR}{\textbf{Monde:} #2}}}
    \newcommandx{\qisun}[2][1=]
        {\setulcolor{QICOLOR}{\ul{#1}}
         \isolated{\textcolor{QICOLOR}{\textbf{Qi:} #2}}}
    \newcommandx{\anjul}[2][1=]
        {\setulcolor{ANJULCOLOR}{\ul{#1}}
         \isolated{\textcolor{ANJULCOLOR}{\textbf{Anjul:} #2}}}
    \newcommandx{\rachel}[2][1=]
        {\setulcolor{RACHELCOLOR}{\ul{#1}}
         \isolated{\textcolor{RACHELCOLOR}{\textbf{Rachel:} #2}}}

    \newcommandx{\guest}[3][1=]
        {\setulcolor{LOCKEDCOLOR}{\ul{#1}} \textcolor{LOCKEDCOLOR}
        {[\textbf{#2:} #3]}}
}{}

\ifthenelse{\equal{\status}{0}} {          
    
}{}
\ifthenelse{\equal{\status}{1}} {          
    
}{}
\ifthenelse{\equal{\status}{2}} {          
    
}{}
\ifthenelse{\equal{\status}{3}} {          
    
}{}
\ifthenelse{\equal{\status}{4}} {          
    
}{}

\ifthenelse{\equal{\status}{0}} {
    \newcommand{\badge}[2]{\colorbox{#1}{\small\textcolor{WHITE}{\texttt{#2}}}}
    \newcommand{\headerBadge}[2]{\hspace*{\fill}\badge{#1}{#2}}

}{
    \newcommand{\badge}[2]{}{}
    \newcommand{\headerBadge}[2]{}{}

}

\newcommand{\greencheck}{{\color{Green}\cmark}\xspace}
\newcommand{\green}{\cellcolor{Green!12.5}\greencheck}
\newcommand{\yellowcheck}{{\color{YellowOrange}(\cmark)}\xspace}
\newcommand{\yellow}{\cellcolor{YellowOrange!12.5}\yellowcheck}
\newcommand{\redcheck}{{\color{red}\xmark}\xspace}
\newcommand{\red}{\cellcolor{red!12.5}\redcheck}
\newcommand{\graycheck}{{\color{black}\textendash}\xspace}

\definecolor{bestgray}{gray}{0.65}   
\definecolor{secondgray}{gray}{0.80} 
\definecolor{thirdgray}{gray}{0.92}  

\acmDOI{}
\title{HyperLens: Behavior-Guided Exploration of Optical Design Spaces for Discovering Diverse Lens Designs}

\author{Hisham Hanif}
\email{hisham26@cs.unc.edu}
\affiliation{%
  \institution{University of North Carolina at Chapel Hill}
  \state{NC}
  \country{USA}
}
\author{Debabrata Mandal}
\email{debman@cs.unc.edu}
\affiliation{%
  \institution{The University of North Carolina at Chapel Hill}
  \state{NC}
  \country{USA}
}
\author{Praneeth Chakravarthula}
\email{cpk@cs.unc.edu}
\affiliation{
    \institution{University of North Carolina at Chapel Hill}
    \state{NC}
    \country{USA}
}

\renewcommand{\shortauthors}{Hanif, et al.}

\begin{document}
\setlength{\bibsep}{0.05pt}
\begin{teaserfigure}
  \includegraphics[width=\textwidth]{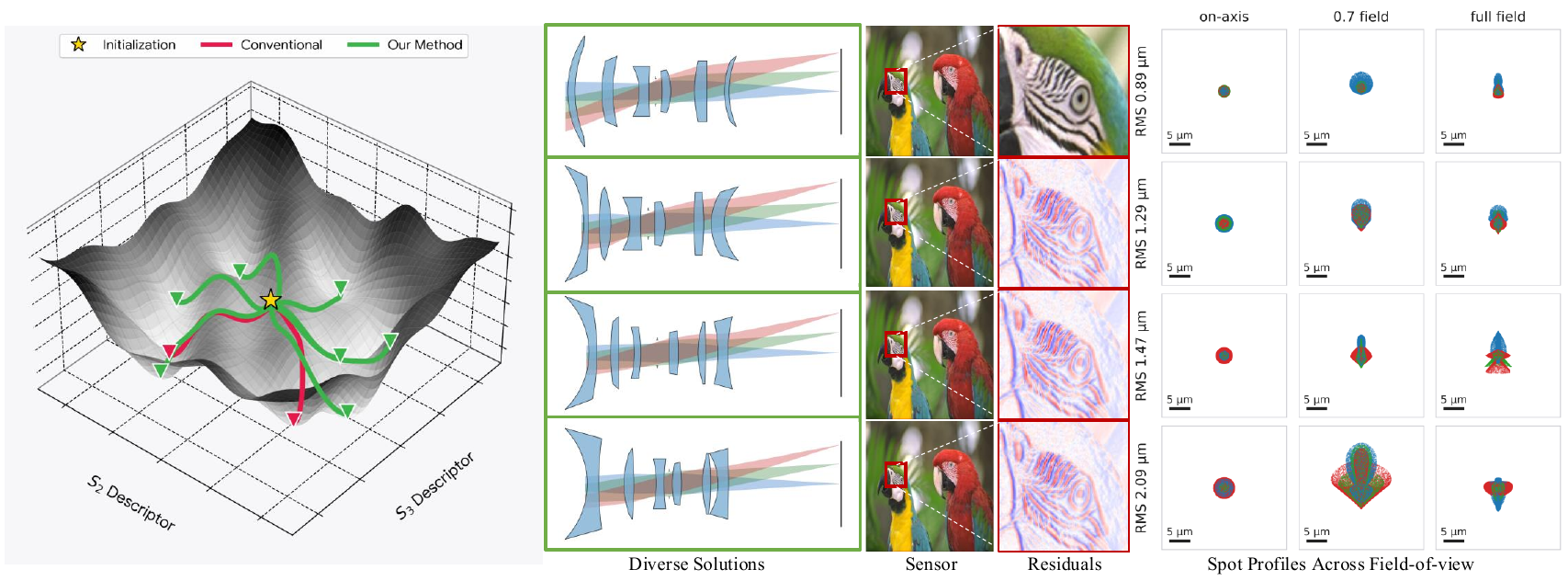}
  \caption{
We explore the high-dimensional optical design space using physically grounded behavior descriptors (left) to recover an optically diverse set of lens designs (middle). Rather than relying on a scalar RMS spot objective alone to guide the search, we incorporate gradient signals from Seidel aberration coefficients to traverse the design space. We report a consistent diversity improvement of 3× to 26× over baseline methods while remaining competitive in performance (right), with a typical run taking roughly an hour.
}
  \label{fig:teaser}
\end{teaserfigure}

\begin{abstract}
    
Designing high-performance lens systems remains a difficult and iterative process, where success is heavily dependent on the initial design choice in a highly non-convex space. 
Existing automated methods typically optimize a single solution or produce unstructured sets of candidates, 
offering little insight into alternative designs or the extent of design space exploration.
As a result, discovering multiple viable, structurally distinct lens configurations for a given specification remains a central challenge.

We introduce HyperLens, a framework that reformulates \textit{ab initio} lens design as a structured design space exploration problem.
Instead of following a single optimization trajectory, our method leverages quality-diversity search to map out a highly diverse landscape of candidate designs. 
To prevent premature convergence and efficiently escape local minima, we guide this exploration using Seidel aberration coefficients.
This pushes the algorithm to discover structurally distinct optical configurations and extract the most promising candidates from this behavior space.
We demonstrate that, across lens systems of increasing complexity, a single run of our method recovers canonical designs and viable alternative configurations with comparable performance.
By structuring the exploration phase, HyperLens reduces the end-to-end automated lens design process to a matter of hours, providing a practical tool for fast and systematic lens design discovery.

\end{abstract}

\setcopyright{none}
\settopmatter{printacmref=false}
\renewcommand\footnotetextcopyrightpermission[1]{}
\pagestyle{plain}

\maketitle

\section{Introduction }
\label{intro}

Lens design is inherently challenging due to the complexity of the underlying design space. 
Even moderately complex multi-element systems require balancing tightly coupled parameters such as curvatures, thicknesses, spacings, and materials against multiple performance metrics that are often competing or weakly correlated.
This results in a highly non-convex solution landscape with a combinatorially large number of local minima.
As a result, the quality of a final design depends strongly on the choice of initial configuration, but identifying such ``good'' starting points remains difficult. 

Several approaches have been proposed to automate lens design.
Deep Learning based methods \cite{cote2021lensnet, cote2019, optineuro} trained on existing lens design datasets can predict lens configurations for a given specification.
However, they are limited to the topologies and element sequences present in the training data and do not generalize well to new configurations. 
Curriculum-based methods \cite{yang2024curriculum, wang2022dO} build designs progressively by increasing design complexity, but follow a single trajectory through the design space. 
This makes recovery from poor intermediate solutions difficult without expert intervention.
Evolutionary and stochastic global search methods explore the design space more broadly \cite{antonov2025qd, antonov2023cooke} but rely on 
curvature-sign patterns and black-box heuristics
that do not reliable capture optical behavior.
Across these approaches, the output is typically a single design or an unstructured collection of candidates, without a principled way to organize 
solutions or assess coverage of the design space.


\begin{table}[!t]
    \setlength{\tabcolsep}{0em}
    \centering
    \footnotesize
    \caption{
        Comparison of related work with our HyperLens framework, where each criterion is fully~\greencheck, partially~\yellowcheck, not met ~\redcheck, or not applicable ~\graycheck. 
        See text for discussion.}
    \begin{tabularx}{\linewidth}{m{0.24\linewidth}XXXXXX}
    \toprule
    &
    {\footnotesize Curriculum Learning \shortcite{yang2024curriculum}} &
    {\footnotesize LensNet \shortcite{cote2021lensnet}} &
    {\footnotesize OptiFusion \shortcite{gao2025qgso}} &
    {\footnotesize LDG-EA ~\shortcite{antonov2025qd}} &

    {\footnotesize Ours} \\
    \midrule
    \multicolumn{6}{l}{\textbf{Model Characteristics}}\\ 
    \midrule
    Ab Initio  & 
    \green & 
    \green & 
    \green & 
    \red & 
    \green \\
    Diversity & 
    \red & 
    \yellow & 
    \green & 
    \green & 
    \green \\
    Scalability & 
    \yellow & 
    \red & 
    \yellow & 
    \red & 
    \green \\
    Fast Exploration  & 
    \red & 
    \red & 
    \red &
    \red & 
    \green \\
    Flexible Constraints & 
    \green & 
    \red & 
    \yellow & 
    \red & 
    \green \\
    \bottomrule

\end{tabularx}
    \label{tab:related_work}
\end{table}

We introduce HyperLens, a framework that advances lens design exploration by departing from geometric heuristics to differentiable and physically grounded optical behavior.

We use Seidel third-order aberration coefficients as these descriptors.
They capture the primary aberrations and directly characterize the optical behavior of the system. 
For the large number of raw, unrefined candidates produced during search, Seidel coefficients offer a signal-rich and physically meaningful way to discriminate designs.
Unlike high-dimensional lens parameters, they can be evaluated at negligible cost using only two ray traces. 
This allows the search to treat unpolished candidates as informative instead of discarding them early, forming the basis for assembling a diverse and optically meaningful collection of designs.
We use these descriptor axes to construct a quality-diversity archive that stores the best candidate at each descriptor coordinate.
Instead of collapsing optical performance into a single, opaque loss value (e.g., spot size), these axes disentangle the components of imaging error.
This enables organizing the complex, high-dimensional search space into physically meaningful design families in the low-dimensional behavior space.


We evaluate HyperLens on lens configurations of increasing complexity, ranging from triplets to six- and seven-element systems.
In each case, a single run populates the archive with structurally distinct design families, recovering well-known canonical forms (e.g., Cooke triplet and Double-Gauss derivatives) alongside novel alternative configurations.
This is a result of our framework's ability to promote diversity along physically meaningful axes. 
By preserving designs that appear initially suboptimal, HyperLens navigates the non-convex landscape to discover deeper local minima that greedy local solvers fail to reach.
Overall, HyperLens provides a practical tool for lens design exploration, producing a structured collection of high-performance priors in a matter of hours, that would otherwise require extensive manual effort.

\section{Related Work}
\subsection{Lens Design as Non-Convex Optimization}
The standard lens design pipeline starts from expert priors and refines them with Damped Least Squares (DLS) \cite{pedrotti, zemax, codev, laikin2006lensdesign, levenberg1944, meiron1965dls}. Although DLS is fast and accurate near a good solution, it is entirely local, making the final design depend critically on the starting point~\cite{vanturnhout2009basins}.

A body of work attempts to address this by generating multiple, well-placed starting points. 
Escape function methods~\cite{isshiki1995escape} penalize proximity to known minima, while saddle point construction~\cite{vanturnhout2009chaotic, vanturnhout2015saddle} traverses between adjacent basins.
However, both fail to produce structurally distinct minima. 
Betensky~\cite{betensky1993} introduced structural mutation while preserving first-order behavior, and Sun et al.~\cite{sun2015lensfactory} extended it to off-the-shelf element libraries.
Population-based methods~\cite{gagne2008, menke2018, zhang2020pso,guo2019pso, carneiro2016}, although maintain candidate sets and target diversity in objective or parameter space, they do not address diversity in optical behavior.
Consequently, populations collapse toward the same family, sampling the design space without optical structure to guide them.

Commercial tools~\cite{codevGS, zemax} implement a similar restart-with-DLS principle but offer no formal coverage guarantee over behaviorally distinct solutions. Recent advances in differentiable ray tracing~\cite{tseng2021, wang2022dO, teh2024aperture} opens a different regime where the loss landscape is traversable by gradient descent. 
Curriculum-based methods~\cite{yang2022diffrt, yang2024curriculum} exploit this by staging the optimization through increasing complexity and growing aperture.
These improve convergence within a topology, but each run still produces a single design with no indication of coverage.

\subsection{Automated Discovery and Diversity}
Multiple well-placed priors reduce the chance of all descent directions collapsing into the same poor basin~\cite{kononova2021niching}.
C\^ot\'e et al.~\cite{cote2019, cote2021lensnet} demonstrated that deep networks can generate starting points from a lens database, but their diversity is bounded by the training distribution.
Gao et al.~\cite{gao2025qgso} and Zoric et al.~\cite{zoric2024sa} combine genetic algorithms, simulated annealing, and gradient refinement to produce multiple jointly optimized solutions, but these stochastic restart strategies offer no guarantee of behavioral distinctness.

Methods that address discrete topology face the additional difficulty of a loss landscape whose dimensionality changes with element count. 
To address this, \citet{teh2025disccont} combine differentiable optimization with transdimensional Markov Chain Monte Carlo (MCMC) mutations, OptiNeuro~\cite{optineuro} prunes from over-parameterized starts, and Zori\'c et al.~\cite{zoric2025llm} use a large language model (LLM) to control discrete topology choices in a commercial environment. 
While each automate a previously manual step, they all remain single-trajectory approaches producing one design per run, with no joint comparison across configurations.
Across these methods, diversity is a byproduct of restarts or population dynamics rather than an explicit search objective. 
Additionally, these stochastic methods typically require massive computational budgets due to the volume of forward evaluations required (e.g., millions of ray traces). 

\subsection{Evolutionary Strategies and Quality-Diversity}
Evolution strategies (ES) such as covariance matrix adaptation (CMA) are black-box optimization algorithms, especially for continuous search spaces.
Nagata~\cite{nagata2004cma} first applied CMA-ES~\cite{hansen2001cmaes} to lens design, with Mar\'ee et al.~\cite{maree2018hillvalley} extending it via hill-valley clustering for sub-populations across basins.
These keep diversity implicit in population dynamics but operate in parameter spaces with no mechanism to guide the exploration coverage.

Quality-diversity (QD) reframes the problem by populating an archive indexed by descriptors, retaining the best solution per cell.
MAP-Elites~\cite{mouret2015mapelites} introduced this approach with subsequent applications across robotics and engineering~\cite{cully2015robots, gaier2018dataefficient, lim2022dynamics}, but its reliance on direct parameter mutation scales poorly with dimensionality. 
Differentiable QD~\cite{fontaine2020covariance} addresses this by using gradients of both the objective and the descriptors. CMA-MEGA~\cite{fontaine2021differentiable} combines this with CMA-ES covariance adaptation, filling archives orders of magnitude faster than zeroth-order methods.

In optics, Antonov et al.~\cite{antonov2023cooke, antonov2025qd} identified distinct Cooke triplet solutions via basin analysis and introduced a QD framework using geometric curvature-sign patterns as descriptors. 
However, geometric descriptors cannot capture optical behavior reliably as two designs with different curvature-sign patterns can produce nearly identical aberration profiles.
Additionally, as they are non-differentiable by construction, no gradient information can be used to steer the search toward unexplored regions.

To our knowledge, we present the first differentiable QD framework for practical \textit{ab initio} lens design. By guiding gradient-based exploration with physically grounded optical descriptors, our approach enables fast and efficient automated lens discovery.

\section{Method}
\begin{figure}
  \centering
  \includegraphics[width=\linewidth]{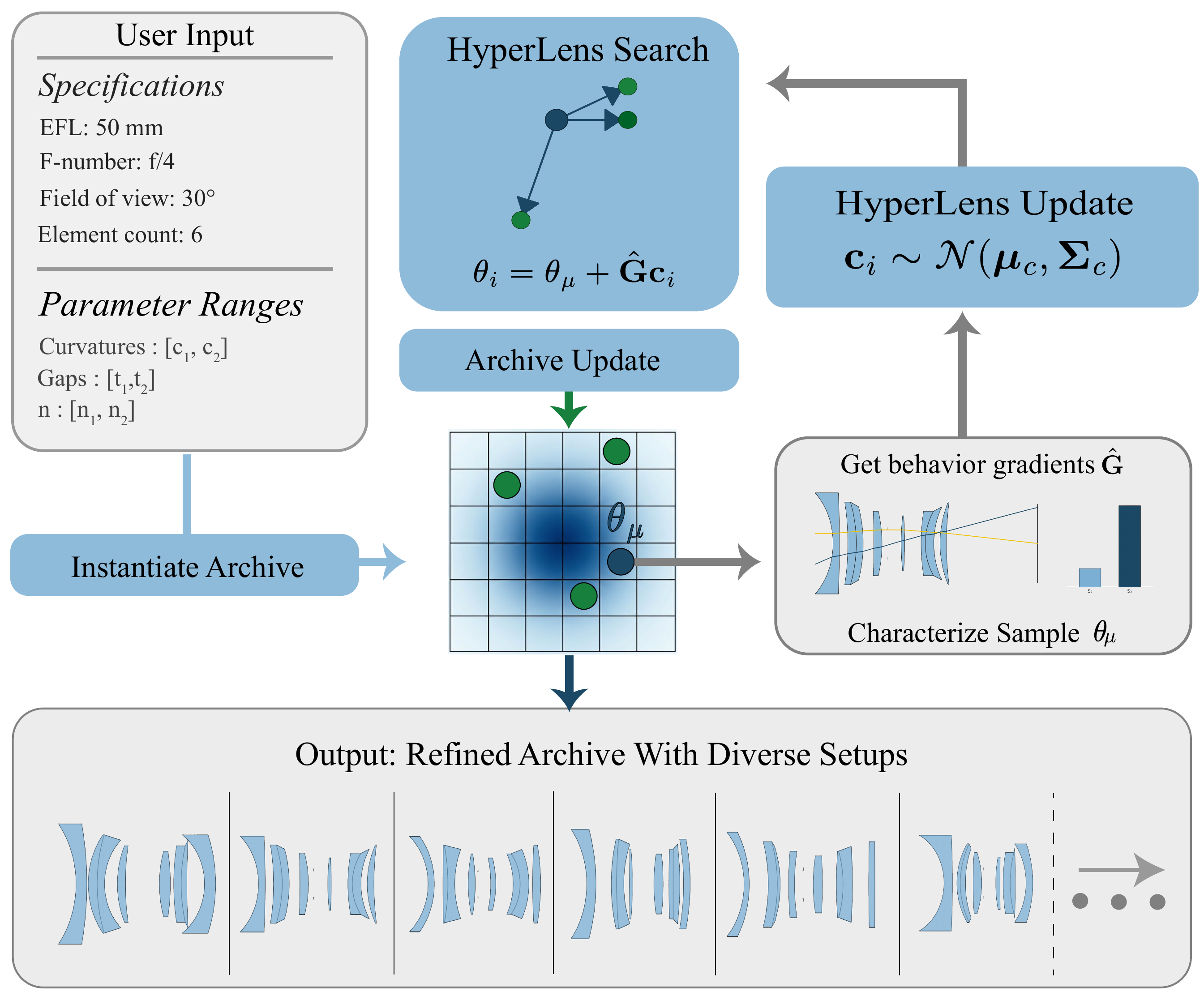}
  \caption{\textbf{Overview.} We iteratively refine an archive defined in the behavior
space. Every cell is occupied by the best sampled design encountered with a
particular Seidel decomposition profile. The archive update mechanism and
the gradient definition and linear combination process are described in
\S\ref{sec:algorithm}. In summary, the search mechanism is rewarded through
either finding novel samples or beating a cell's incumbent. The designer
receives a behavior-indexed archive of diverse designs which can be refined
with downstream optimizers.}
  \label{fig:overview}
\end{figure}

\subsection{Behavior-indexed lens search}
\label{sec:problem-setup}

An optical system with $K$ refracting lens surfaces is described typically by a parameter vector $\bm{\theta} \in \mathbb{R}^n$ collecting the per-surface curvatures, thicknesses, material parameters, and back focal distance. 
Each parameter is bounded by its physical limits. 
The design space $\Theta \subset \mathbb{R}^n$ is the set of vectors $\bm{\theta}$ satisfying these bounds. 
Given a target specification (e.g., focal length, $f$/number, field of view), the goal is to find a parameter vector $\bm{\theta}^* \in \Theta$ minimizing a scalar objective $L$:
\begin{equation}
    \bm{\theta}^* = \arg\min_{\bm{\theta} \in \Theta} L(\bm{\theta}).
\end{equation}
Most traditional lens design methods, especially gradient-based, operate on this formulation.
Although this is well-suited to refine a known-good starting point, this approach is not designed for \textit{ab initio} discovery of multiple structurally distinct high-performance designs---the problem we aim to address.

The objective $L$ is typically defined using the RMS (root mean square) spot radius at the sensor, a single scalar summarizing the distribution of rays at the image plane.
However, two lenses can achieve the same RMS spot size through fundamentally different aberration structures. For instance, one design may be dominated by residual spherical aberration, while another may balance coma and astigmatism to reach a similar error level.
Although these systems share the same objective value, they occupy different regions of the design landscape and exhibit very different refinement behavior.
Geometric optics tells us that the aberrations of a lens system can be decomposed into a set of physically meaningful components (e.g., coma, astigmatism), each with its own dependence on the lens parameters (Section~\ref{sec:behavior-search}).
However, conventional optimization collapses these components into a single scalar objective, preventing the search from reasoning about the underlying optical behavior of the system.




We overcome this limitation by adding an optical behavior indexing structure over the minimization objective $L$. 
Specifically, we define a behavior map:
\begin{equation}
\mathbf{M} : \Theta \to \mathbb{R}^d,
\end{equation}
a differentiable function operating on the parameter space $\bm{\theta}$, with the output $\mathbf{M}(\boldsymbol{\theta})$ characterizing the optical behavior of the system.
The map is computed directly from the underlying lens physics. In our implementation, it is derived from the Seidel third-order aberration coefficients, described in \Cref{sec:behavior-search}. 
For now, $\mathbf{M}$ can be viewed as a structured description of optical behavior that would otherwise be collapsed into the scalar objective $L$.

With $\mathbf{M}$ in hand, we reformulate lens design as the search for a \textit{family of optima} and not a single optimum: 
\begin{equation}
\boldsymbol{\Phi}(\mathbf{m}) = \arg\min_{\boldsymbol{\theta} \in \Theta} L(\boldsymbol{\theta}) \quad \text{s.t.} \quad \mathbf{M}(\boldsymbol{\theta}) = \mathbf{m}
\end{equation}
where $\boldsymbol{\Phi}(\mathbf{m})$
denotes the best lens design exhibiting optical behavior $\mathbf{m}$.
Instead of returning one globally optimal design, the search now returns a collection of high-performing designs distributed across different regions of behavior space.
In practice, the exact equality constraint is relaxed by discretizing the behavior space into finite cells, each storing its current best design.


Under a conventional scalar objective, two designs with different optical behaviors but similar fitness compete directly, and one is discarded. In our formulation they occupy different cells, allowing both to persist and improve independently, revealing whether they belong to deep or shallow basins of the design landscape.

In practice, we approximate  using a discretized behavior-space archive following the quality-diversity literature, storing one elite per cell; the final output is this structured collection rather than a single lens.
Next, we describe the behavior map $\mathbf{M}$ that exposes the optical structure, otherwise hidden by the scalar objective alone.


\subsection{Seidel Descriptors as Behavior Map}
\label{sec:behavior-search}

\begin{figure}[h]
\centering
\includegraphics[width=\columnwidth]{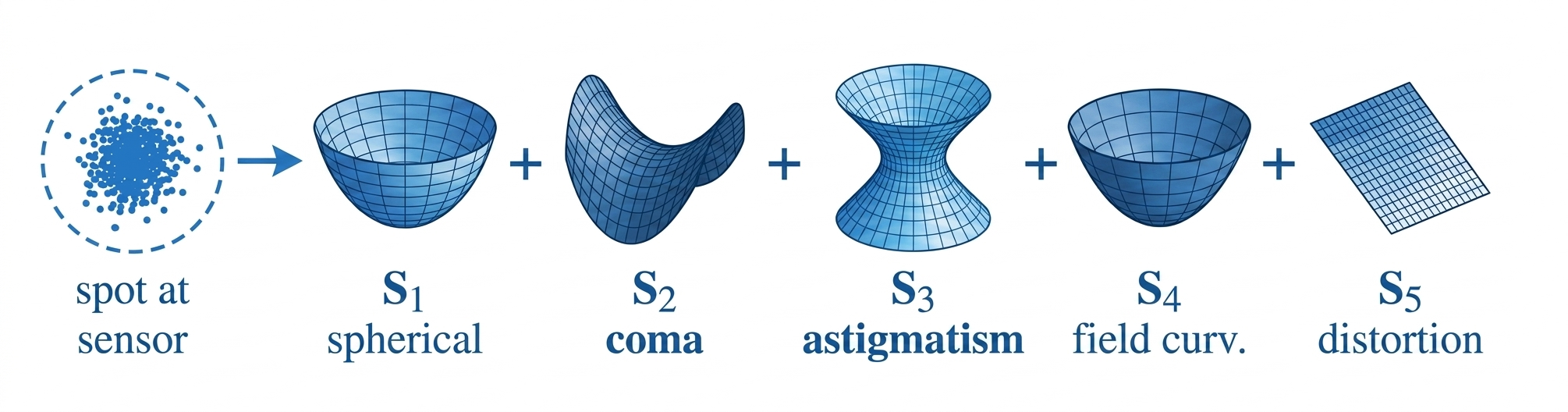}
\caption{Seidel aberration decomposition as behavior descriptors. The spot produced by a sampled lens configuration arises from the superposition of five third-order wavefront aberration modes, each with a characteristic shape over the exit pupil: spherical ($S_1$, $\rho^4$), coma ($S_2$, $\rho^3\cos\theta$), astigmatism ($S_3$, $\rho^2\cos2\theta$), field curvature ($S_4$, $\rho^2$), and distortion ($S_5$, $\rho\cos\theta$). The decomposition is fully differentiable, enabling gradient-informed exploration of the resulting behavior space.}
\label{fig:seidel_decomposition}
\end{figure}

We construct $\mathbf{M}$ from the Seidel third-order aberration coefficients $(S_1,\ldots,S_5)$ which describe the five primary aberrations of geometric optics (Figure~\ref{fig:seidel_decomposition}). 
The coefficients, including the per-surface contributions and accumulation, are computed using the standard Welford formulation~\cite{welford1986aberrations}. Please see Supplementary Material for relevant equations (\ref{sec:supp-seidel}).
In our experiments, we use $\mathbf{M}(\boldsymbol{\theta}) = (S_2, S_3)$ as the descriptor coordinates, corresponding to coma and astigmatism, since these dominate the off-axis residuals for the apertures and fields considered in this work. We describe the properties of $(S_2, S_3)$ that made them appropriate for our experiments in \ref{sec:supp_alignment}.

The key advantage of the Seidel coefficients is that they directly describe the aberration structure underlying image formation. While the RMS spot radius collapses all residual error into a single scalar, the Seidel decomposition separates this error into physically meaningful components.
As a result, two designs with similar RMS spot values can still occupy very different locations in Seidel space if their aberration profiles differ.
Organizing the archive along Seidel axes therefore organizes it according to the physical sources of image degradation, with each cell corresponds to a specific aberration profile.
This exposes structure that a scalar imaging-quality measure would otherwise collapse.

This representation also provides physically meaningful directions for exploration. 
The gradient of each Seidel coefficient with respect to the lens parameters $\boldsymbol{\theta}$ indicates how a specific aberration changes under perturbation. 
Moving along these gradients therefore changes the optical behavior of the system in an optically meaningful, controlled and interpretable way, rather than along arbitrary parameter directions. 
In practice, this produces candidate designs that differ meaningfully in their aberration structure while remaining physically valid through the constraints of the objective function (Section~\ref{sec:loss}).


A useful property of these descriptors $\{M_j\}$ is that their gradients $\nabla_{\boldsymbol\theta} M_j$ are often directionally aligned with the loss gradient $\nabla_{\boldsymbol\theta} L$ across the design space.
This means that exploring different regions of Seidel space also tends to improve image quality, allowing the search to maintain diversity without fully decoupling exploration from performance.
We study this alignment in Section~\ref{sec:alignment}.
%
%
Moreover, the descriptors are also computationally efficient.
Each coefficient is computed from two ray traces (one marginal, one chief) and a linear accumulation $O(K)$ across the $K$ optical surfaces.
Compared to multi-ray evaluations, these descriptors add negligible compute overhead and their gradients can be obtained directly through automatic differentiation. 
We next describe how the archive is populated during the HyperLens exploration process.


\subsection{Archive-Driven Exploration}
\label{sec:algorithm}




To explore the design space effectively, the search must simultaneously satisfy two objectives: improving image quality whilst preserving diversity across optical behaviors.
Conventional optimizers are designed primarily with the first objective in mind.
Our approach achieves the second objective by exploring combinations of directions that are optically meaningful. This is built on the behavior descriptor framework introduced in \Cref{sec:behavior-search}.
To achieve this, we use a differentiable quality-diversity optimizer based on CMA-MEGA~\cite{fontaine2021differentiable}.
We ultimately combine two types of informative gradient signals: a) the descent direction of the image-quality objective $L$, and b) the descriptor gradients that move the design toward different optical behaviors.

This search process is implemented by sampling via generations of weighted combinations that, by definition, vary simultaneously in both performance and optical behavior.
The overall procedure is summarized in Algorithm~\ref{alg:hyperlens}.

At each iteration, we maintain a current search point $\boldsymbol\theta_\mu$,
the parameter vector around which a population of candidates is sampled.
We stack the available normalized gradient directions as columns of a matrix
\begin{equation}
\label{eq:gradient_matrix}
\hat{\mathbf{G}} \;=\;
\bigl[\,-\nabla_{\boldsymbol\theta} L,\;
\nabla_{\boldsymbol\theta} M_1,\;\ldots,\;
\nabla_{\boldsymbol\theta} M_d \,\bigr],
\end{equation}
with columns normalized to unit length so that each direction contributes
on the same scale. The first column is the descent direction on $L$;
the remaining columns are the descriptor gradients defined in
Section~3.2. A candidate is then generated by sampling a coefficient
vector $\mathbf{c}_i$ from a learned Gaussian distribution and stepping
along the corresponding linear combination of these directions:
\begin{equation}
\boldsymbol\theta_i \;=\; \boldsymbol\theta_\mu + \hat{\mathbf{G}}\,\mathbf{c}_i,
\qquad \mathbf{c}_i \sim \mathcal{N}(\boldsymbol\mu_c, \boldsymbol\Sigma_c).
\end{equation}
The Gaussian's mean $\boldsymbol\mu_c$ and covariance $\boldsymbol\Sigma_c$
encode which combinations of the available directions have been productive
in past iterations, and are updated by CMA-ES rules described below.
We constrain the first coefficient of $\mathbf{c}_i$ to be non-negative, so each candidate is sampled along the descent direction on $L$ rather than against it; we adopt this deviation from textbook CMA-MEGA because random initialization of $\boldsymbol{\theta}_\mu$ far from any basin and the descent direction carries most of the productive signal early. Each candidate is evaluated and inserted into the archive if its cell is empty or its $L$ falls below the current cell incumbent (the elite for that cell).

\paragraph{Archive-improvement ranking.}
The candidates in each batch are ranked according to the improvement each of them produces in the archive. A candidate scores by either being optically interesting enough (filling a previously empty cell (i.e finding a new point in the optical behavior space)) or by being competent enough (Replacing an incumbent (i.e having a higher fitness)). A candidate that fills an empty cell or displaces a weak incumbent can rank highly even when its absolute fitness is mediocre. A candidate with excellent fitness that lands in a cell already occupied by a better design ends up ranking low and gets rejected. This ranking mechanism is what couples the search to the archive structure. The optimizer is jointly rewarded for both competency and diversity.

\paragraph{Coefficient adaptation.}
The distribution $\mathcal{N}(\boldsymbol{\mu}_c, \boldsymbol{\Sigma}_c)$ is updated using standard CMA-ES rules~\cite{hansen2001cmaes} applied to the archive-improvement ranking. Adaptation operates entirely in the $(d{+}1)$-dimensional coefficient space, not in the $n$-dimensional parameter space. The CMA subproblem is therefore three-dimensional in our experiments (one fitness gradient plus two descriptor gradients), regardless of element count. This decoupling is what allows the method to scale to high-dimensional lens systems without per-problem covariance tuning, as Section 4 demonstrates.

The archive is seeded by evaluating $N_{\mathrm{seed}}$ uniformly sampled parameter vectors, with $\boldsymbol{\theta}_\mu$ initialized to the highest-fitness seed and grid bounds calibrated from the observed range of seed behaviors. Candidates that violate the physical-feasibility constraints defined below in Section ~\ref{sec:loss} are penalized in fitness but still contribute behavior coordinates and gradients, so the search retains signal near the boundary of the feasible region with penalties driving the population away from infeasible cells over successive iterations.

\begin{algorithm}
\caption{HyperLens inner loop (one CMA-MEGA iteration)}
\label{alg:hyperlens}
\begin{algorithmic}[1]
\Require Search point $\boldsymbol\theta_\mu$, coefficient distribution $\mathcal{N}(\boldsymbol\mu_c, \boldsymbol\Sigma_c)$, archive $\mathcal{A}$
\Ensure Updated $\boldsymbol\theta_\mu$, $\mathcal{N}(\boldsymbol\mu_c, \boldsymbol\Sigma_c)$, $\mathcal{A}$
\State Compute $\mathbf{G} \leftarrow [\,-\nabla_{\boldsymbol\theta} L \;\; \nabla_{\boldsymbol\theta} M_1 \;\; \cdots \;\; \nabla_{\boldsymbol\theta} M_d\,]$ at $\boldsymbol\theta_\mu$
\State Normalise: $\hat{\mathbf{G}} \leftarrow$ column-wise unit scaling of $\mathbf{G}$
\For{$i = 1, \ldots, p$} \Comment{population size $p$}
    \State Sample $\mathbf{c}_i \sim \mathcal{N}(\boldsymbol\mu_c, \boldsymbol\Sigma_c)$, then set $c_{i,0} \leftarrow |c_{i,0}|$
    \State $\boldsymbol\theta_i \leftarrow \boldsymbol\theta_\mu + \hat{\mathbf{G}}\,\mathbf{c}_i$
    \State Clip $\boldsymbol\theta_i$ to parameter bounds $\Theta$
    \State Evaluate $L(\boldsymbol\theta_i)$ and behavior $\mathbf{M}(\boldsymbol\theta_i)$
    \State Insert $\boldsymbol\theta_i$ into $\mathcal{A}$ if cell empty or $L(\boldsymbol\theta_i)$ below incumbent
\EndFor
\State Rank candidates by archive improvement
\State Update $\boldsymbol\mu_c, \boldsymbol\Sigma_c$ via CMA-ES rules on ranked coefficients
\State $\boldsymbol\theta_\mu \leftarrow$ recombination of top-ranked candidates
\end{algorithmic}
\end{algorithm}

\subsection{Objective and constraints}
\label{sec:loss}
The search optimizes a composite objective $L$ that combines imaging
quality with differentiable penalties for specification compliance and
physical feasibility. The imaging-quality term is the mean RMS spot
radius across field points $\mathcal{F}$ and design wavelengths
$\Lambda$,
\begin{equation}
\mathrm{RMS}(\boldsymbol\theta) \;=\;
\frac{1}{|\mathcal{F}||\Lambda|}
\sum_{k \in \mathcal{F}} \sum_{\lambda \in \Lambda}
\mathrm{RMS}_{k,\lambda}(\boldsymbol\theta),
\end{equation}
with each $\mathrm{RMS}_{k,\lambda}$ computed by tracing $N_{\mathrm{ray}}$
rays sampled across the pupil. The full objective is
\begin{equation}
L(\boldsymbol\theta) \;=\;
\mathrm{RMS}(\boldsymbol\theta)
\,+\, P_{\mathrm{efl}}
\,+\, P_{\mathrm{inv}}
\,+\, P_{\mathrm{f}}
\,+\, P_{\mathrm{int}}
\label{eq:L}
\end{equation}
where $P_{\mathrm{efl}}$ and $P_{\mathrm{fnum}}$ are squared penalties on
the effective focal length and $f$-number relative to their targets, and
$P_{\mathrm{inv}}$, $P_{\mathrm{int}}$ penalize invalid ray traces (rays
that fail to reach the sensor due to vignetting, total internal reflection,
or surface-intersection failure) and inter-element collisions. Lower $L$
corresponds to a better design; the search and ranking machinery operate on the signed quantity $-L$ so that fitness increases with quality, following the QD convention. Full forms of the penalty terms are given in the supplement \ref{sec:supp-penalties}.
Moreover, the f-num constraints are also discussed in \ref{supp:fnum_constraints}.

Raw imaging quality alone is insufficient, since many configurations in
the high-dimensional design space are physically implausible or fail the
specification.Rather than enforcing rigid constraints, the soft penalties shape the loss landscape so the search can navigate it differentiably, with the refinement stage (below) driving specifications to numerical precision.

\paragraph{Power-distribution parameterization.}
Commercial tools enforce focal length by eliminating one curvature analytically from the others~\cite{bociort2003,zemax,codev}. During broad search this forces the eliminated surface to absorb the full focal-length residual, taking extreme values that dominate the system and couple all aberration measures. We instead parameterize over the power distribution~\cite{sasian1998power}: with $\phi_k = (n_k - 1)c_k$ denoting thin-lens surface power, the search operates on normalized fractions $\pi_k = \phi_k / \sum_j \phi_j$ summing to one, with total power fixed at $1/f_{\mathrm{target}}$. The thin-lens approximation introduces a few-percent EFL deviation at realistic thicknesses, which the refinement stage closes.


\paragraph{Refinement.}
After the search terminates, each elite above a fitness threshold is polished independently with L-BFGS-B, a quasi-Newton optimizer with box constraints, under the same physical bounds, with spec-penalty weights tightened to drive EFL and f-number to numerical precision. The polish runs in tens of quasi-Newton steps per elite, cheap enough that we refine every above-threshold cell rather than triaging on raw fitness; Section~\ref{sec:persistence} shows raw fitness is a poor predictor of refined depth. The output of the full pipeline is the archive together with the polished designs derived from its above-threshold elites, spanning structurally distinct regions of behavior space.

\section{Results}
\label{sec:results}

\subsection{Experimental setup}\label{sec:setup}
 
We evaluate on three topologies: a triplet (19~parameters), a sixlet
(37), and an octuplet (45, with two cemented
interfaces).  All surfaces are spherical.  Forward ray tracing
follows \cite{yang2024curriculum}; Seidel coefficients are computed
analytically from the paraxial trace via the Welford recursion
(See ~\ref{sec:supp-seidel}).  The descriptor coordinates
are $\mathbf{M}(\boldsymbol{\theta}) = (S_2, S_3)$, corresponding to
coma and astigmatism, throughout all experiments. The triplet configuration results are shown in Supplementary~\ref{sec:supp_ablation}.
 
We compare against a parameter-space baseline that combines
simulated annealing, genetic crossover, and local gradient polish,
configured as favorably as possible within its own framework.  Both
methods receive identical problem definitions, the same
100{,}000-evaluation budget, and the same L-BFGS-B refinement
protocol on their respective outputs.  The full pipeline completes in
under one hour on a single 18-core CPU workstation for every
topology tested.

\subsection{Descriptor gradients as structured descent signal}
\label{sec:alignment}

The descriptor gradients we use as behavior axes are structurally
aligned with the loss gradient itself. Across four topologies, the
mean $|\cos(-\nabla_{\boldsymbol{\theta}} L,
\nabla_{\boldsymbol{\theta}} M_j)|$ for $M = (S_2, S_3)$ ranges from
$0.41$ to $0.70$, consistently $3\times$ to $5\times$ above the
random-projection null at matched dimensionality, with no random
projection out of $200$ reaching any Seidel alignment value on any
topology (Table~\ref{tab:alignment}).

\begin{table}[t]
  \centering
  \caption{Mean cosine alignment $|\cos(-\nabla L, \nabla M_j)|$
    between the loss descent direction and each descriptor gradient,
    measured over all CMA-MEGA generations at $50{,}000$ evaluations.
    Random null: mean $|\cos|$ over $200$ random projections of matched
    dimensionality.}
  \label{tab:alignment}
  \small
  \begin{tabular}{lcccc}
    \toprule
    Topology & $\theta$-dim & $|S_2|$ & $|S_3|$ & Rand.\ null \\
    \midrule
    Triplet            & 19 & 0.616 & 0.701 & 0.183 \\
    Sixlet (APS-C)     & 37 & 0.501 & 0.478 & 0.136 \\
    Octuplet (APS-C)   & 45 & 0.414 & 0.423 & 0.121 \\
    \bottomrule
  \end{tabular}
\end{table}

\begin{table}[t]
  \centering
  \caption{HyperLens vs baseline at matched $100{,}000$ evaluations on
    a $50\,\text{mm}$ $f/4$ APS-C specification.
    $\varepsilon$-distinct: greedy filter on normalized parameter
    vectors at $\varepsilon{=}0.20$. Refined pools capped at top-$500$ by fitness to bound L-BFGS-B compute} 
  \label{tab:results_headline}
  \small
  \begin{tabular}{lcccc}
    \toprule
    & \multicolumn{2}{c}{Sixlet (37-D)} & \multicolumn{2}{c}{Octuplet (45-D)} \\
    \cmidrule(lr){2-3} \cmidrule(lr){4-5}
    & HL & Baseline & HL & Baseline \\
    \midrule
    Refined pool size       & 500  & 16   & 500  & 13   \\
    Designs $<100\,\mu$m    & 344  & 13   & 273  & 11   \\
    Designs $<30\,\mu$m     & 62   & 4    & 35   & 2    \\
    Min refined RMS ($\mu$m)& 7.86 & 21.65& 4.78 & 6.64 \\
    $\varepsilon$-distinct  & 99   & 16   & 42   & 13   \\
    \bottomrule
  \end{tabular}
\end{table}

Stepping along a descriptor
gradient is therefore stepping along a descent direction on the loss,
and the search refines candidates through a low-dimensional structured
basis rather than navigating the full high-dimensional parameter space.

This regime is unusual for quality-diversity search. Standard QD
assumes descriptors are independent of the objective, with the
diversity-exploration tradeoff arising from that independence. Our
descriptors are physical components of the objective itself: the
Seidel coefficients are exactly the modes that the loss aggregates
into a scalar RMS, so perturbing one tends to perturb the total in
the same direction. The CMA-MEGA emitter samples candidates as linear
combinations of $-\nabla L$ and the descriptor gradients
(Eq.~\ref{eq:gradient_matrix}); because each $\nabla M_j$ carries
real descent signal, every sampled direction tends to improve fitness
while simultaneously moving through a different region of behavior
space.

The alignment is partial, not complete, and this matters. At cosine
values of $0.4$ to $0.7$, descriptor gradients share enough direction
with the loss to keep candidates physically viable, but retain enough
independent component to steer the search toward distinct aberration
profiles. We use $S_2$ (coma) and $S_3$ (astigmatism) specifically
because they sit in this intermediate regime. Were a descriptor's
alignment to approach $1$, it would reduce to a near-proxy of the loss
and collapse the diversity the archive is designed to preserve. Were
it near the random null, the descriptors would decouple from
performance entirely, leaving the search to spend iterations on
candidates with no refinement potential. The $S_2$/$S_3$ pair avoids
both failure modes. A full breakdown across all five Seidel
coefficients for each topology is in Supplementary~\ref{sec:supp_alignment}.

\subsection{Descriptor-guided persistence enables diverse deep basin discovery}
\label{sec:persistence}

We observe that our search mechanism preserves initially incompetent
solutions provided these solutions are behaviorally diverse enough
to be stored, and that these preserved solutions are systematically
improved during subsequent search iterations. The archive indexes
solutions by their optical behavior, not their fitness. A lens with
millimeter-scale RMS still enters the archive if its $(S_2, S_3)$
cell is unoccupied, and once stored it remains available for
re-sampling. Because the descriptor gradients carry partial
loss-descent signal (\S\ref{sec:alignment}), re-sampling such a
parent produces offspring that improve along the loss while
exploring a distinct region of behavior space. Solutions that any
fitness-ranked method would discard become the ancestors of
well-performing designs in the final archive.

\begin{figure}[t]
  \centering
  \includegraphics[width=\linewidth]{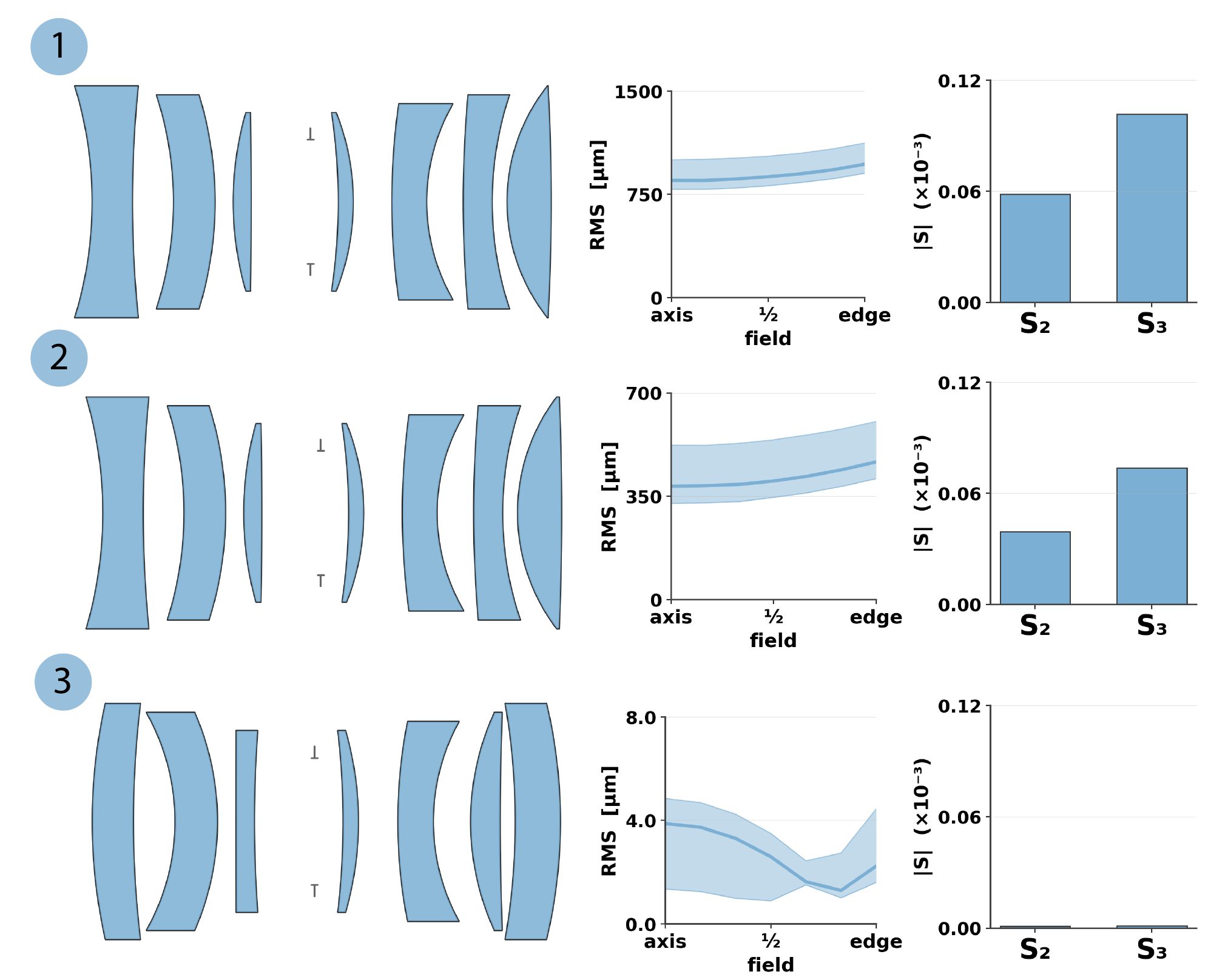}
  \vspace{-4pt}
  \caption{\textbf{Persistence-then-improvement on a seven-element trajectory.}
  Each row: cross-section, RMS spot vs.\ field angle (band = chromatic spread,
  486/587/656\,nm), Seidel $|S_2|$, $|S_3|$ ($\times 10^{-3}$).
  \textbf{(1)}~ancestor stored into an empty cell, gen.~824, $924\,\mu$m RMS.
  \textbf{(2)}~gradient-mixed CMA-MEGA offspring 630 gens later: $443\,\mu$m,
  $2\times$ better than its parent. \textbf{(3)}~after L-BFGS polish:
  $2.7\,\mu$m, a spot-limited solution, aberrations collapse to zero. Without
  the persistence of~(1), the basin at~(3) is inaccessible.}
  \label{fig:persistence_demo}
\end{figure}

Figure~\ref{fig:persistence_demo} traces this on the seven-element
run ($100{,}000$ evaluations \ref{quad_sept}, $4{,}167$ generations). Stage~(1):
an ancestor stored at generation~824 with a field-averaged spot
RMS of $924.5\,\mu\text{m}$, admitted only because its
$(S_2, S_3)$ cell was previously empty. Stage~(2): $630$
generations later, a single CMA-MEGA emission from this parent
produces an offspring at $443.1\,\mu\text{m}$, a $2\times$
improvement from one gradient-mixed step with no L-BFGS applied.
Stage~(3): standard L-BFGS polish drives the same design to
$2.7\,\mu\text{m}$, the deepest result of the entire run. Without
the persistence of the ancestor at~(1), the basin at~(3) is
unreachable. This is the mechanism by which the framework reaches
basins beyond fitness-ranked parameter-space search
(Figure~\ref{fig:sixlet-hull}).

\subsection{Design diversity on the sixlet and octuplet}
\label{sec:results_sixlet_octuplet}

Behavior-guided search produces a geometrically broader pool of stable refined lens designs
than parameter-space optimization on both topologies we tested. On the
six-element system ($37$ free parameters) and the eight-element system
($45$ parameters, two cemented interfaces), HyperLens populates regions
of the design space that the baseline does not explore. Both topologies
target a practical APS-C imaging specification:

\begin{itemize}[nosep,leftmargin=1.5em]

  \item Focal length $50\,\text{mm}$, $f/4$, $34\,\text{mm}$ image
        circle (half-field $18.8°$)
  \item Three wavelengths: $486/587/656\,\text{nm}$ (F/d/C lines)
  \item Three field points with weights $1/2/4$ (edge-weighted)
\end{itemize}



%
\noindent The descriptors we use, $S_2$ (coma) and $S_3$ (astigmatism),
are the off-axis aberrations of the Seidel decomposition: $S_2$ scales
linearly with field angle, $S_3$ quadratically. Organizing the archive
by $(S_2, S_3)$ structures the search around the physically dominant
sources of image degradation at this field.

\begin{figure*}[h]
    \centering
    
    \includegraphics[width=\linewidth]{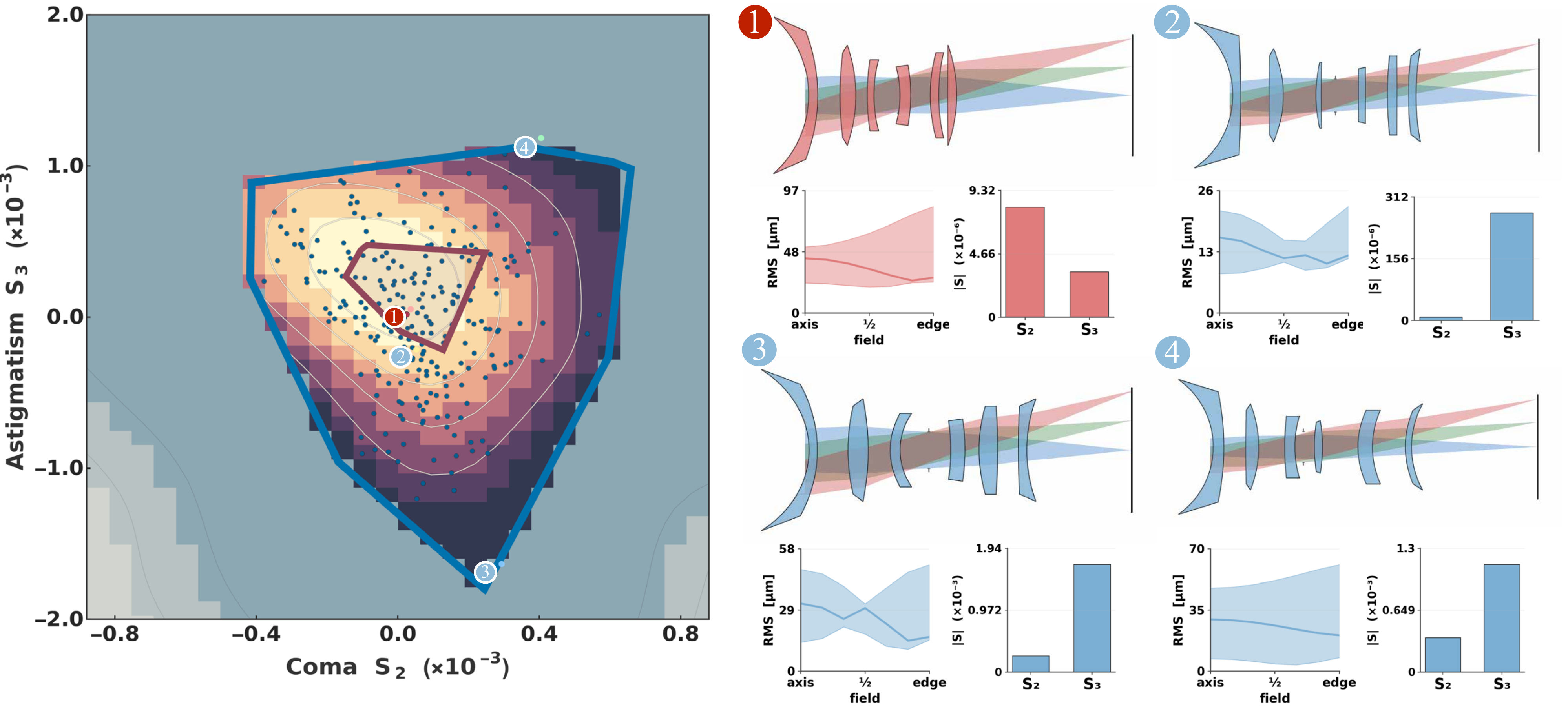}
    \caption{HyperLens (HL) spans a 12$\times$ larger neighbourhood of refinable lens forms than SA+GA in the $(S_2, S_3)$ coma--astigmatism based archive, Not only does it find standard designs reached by baseline approaches, but HL also finds stable designs that the baseline hull doesn't  span. Centre: the HL archive (heatmap $=$ fitness, dots $=$ refined designs), with HL hull in blue and the SA+GA baseline hull in red. We show four sampled designs in particular: one that both approaches can find (red glass, top-left) and three HL-only picks (blue glass) at distinct regions of the HL hull. For each, we show the lens cross-section, a Seidel bar chart for $|S_2|$ and $|S_3|$ ($\times 10^{-3}$), and a stability ribbon plotting RMS spot vs field, where the band's thickness captures chromatic spread across 486/587/656~nm. Thinner, flatter, lower bands are more robust across field and wavelength. One HL-only ribbon almost exactly matches the SA+GA-overlap ribbon despite sitting in a completely different region of $(S_2, S_3)$. We've explained our reasoning for choosing a behavior-space based illustration in \ref{supp:behavior_reasoning}}

    \label{fig:sixlet-hull}
\end{figure*}

Figure~\ref{fig:sixlet-hull} shows the sixlet archive at matched
$100{,}000$-evaluation budget. The HyperLens hull spans a $12\times$
larger neighborhood than the baseline hull in $(S_2, S_3)$ space. We
sample four designs for closer inspection: one from a region both
methods cover (red glass), and three from HyperLens-exclusive regions
(blue glass). The stability ribbon plots serve to demonstrate stability
to perturbations and performance across the field of view. The search
produces designs that have robust RMS-vs-field performance while
occupying diverse points in the behavior space. A parameter-space search
has no mechanism to find these forms because it has no representation of
optical behavior to organize its candidates around.

Table~\ref{tab:results_headline} summarizes
the pool sizes: at the $100\,\mu\text{m}$ quality threshold, HyperLens
produces $344$ refined designs on the sixlet against $13$ for the
baseline, and $273$ against $11$ on the octuplet. 
\\
In order to meaningfully quantify, we count distinctness with Euclidean distance on min-max-normalized parameter vector. We apply a greedy 
$\varepsilon$-distinct filter that accepts a design only if its
normalized parameter distance to every previously accepted design
exceeds $\varepsilon$. This diversity metric is described in greater detail in the supplementary (Section~\ref{diversity_metrics}).

At $\varepsilon{=}0.20$, HyperLens's sixlet pool
contains $99$ distinct lens forms against the baseline's $16$, and on
the octuplet $42$ against $13$. The gap persists at the tighter
$30\,\mu\text{m}$ bar: $62$ vs $4$ on the sixlet, $35$ vs $2$ on the
octuplet. 

The octuplet ratios are smaller than the sixlet's. Both runs use the
same $2048^2$ archive grid and the same $100{,}000$-evaluation budget,
but the octuplet's $45$-dimensional parameter space is harder to cover:
the sixlet archive reaches $1.1\%$ cell occupancy, the octuplet
$1.35\%$. Both are sparse-archive regimes by design. At fixed budget,
the higher-dimensional space receives less refinement signal per cell,
which compresses the diversity gap without closing it.


\section{Discussion}
\label{sec:discussion}

\subsection{Conclusion}\label{sec:conclusion}
 
\begin{figure}[t]
    \centering
    \includegraphics[width=\linewidth]{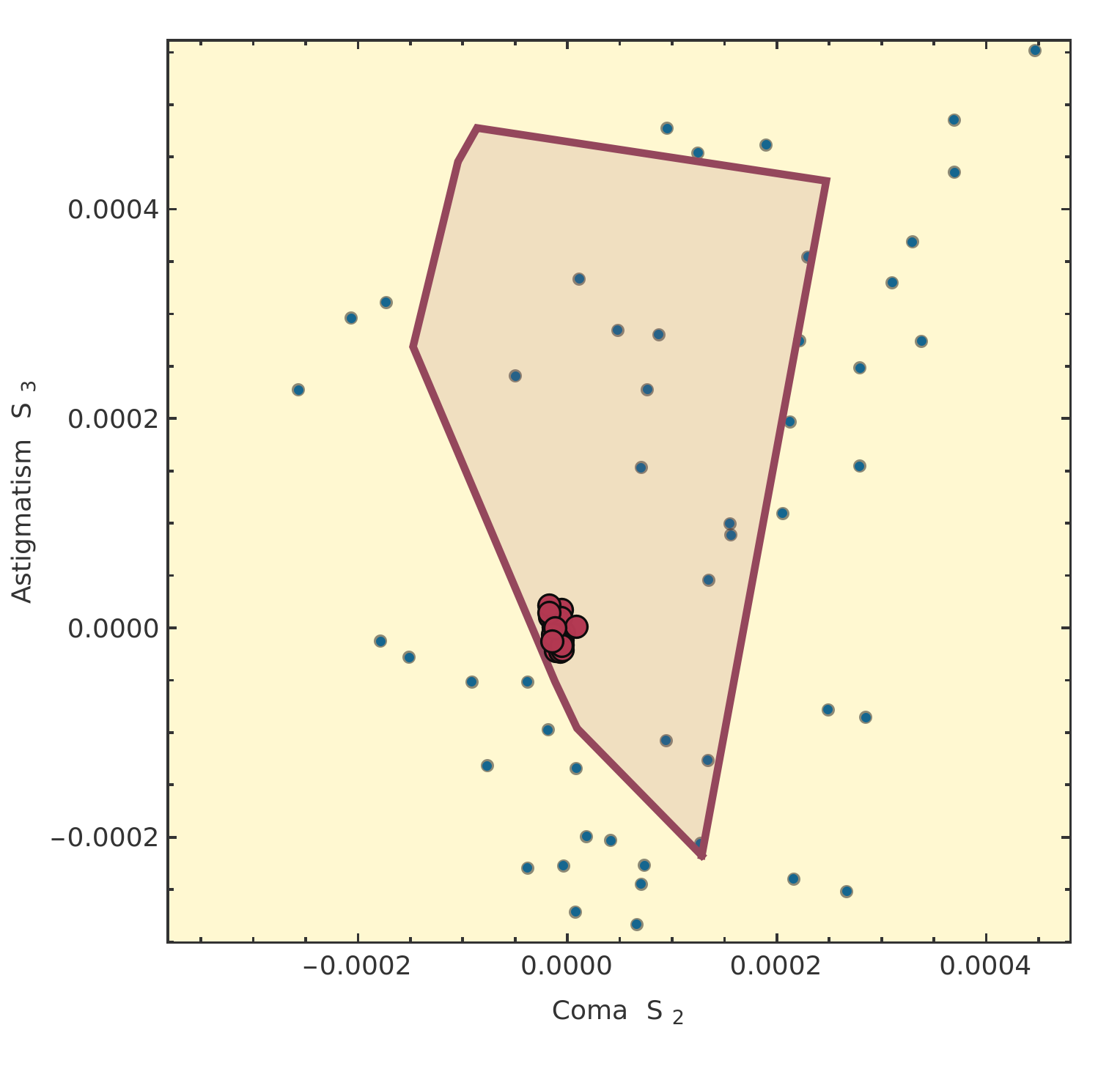}
    \vspace{-4pt}
    \caption{Zoomed view of the SA+GA basin from Fig.~\ref{fig:sixlet-hull}.
    Every refined SA+GA design (red, dark border) collapses into one tight
    cluster inside its hull, while HL designs (blue, RMS $<30\,\mu$m) scatter
    across the same $(S_2, S_3)$ window. Parameter-based search piles into one
    basin; HL spans many.}
    \label{fig:sixlet-saga-zoom}
\end{figure}

HyperLens organizes lens design search around optical behavior
rather than fitness alone.  The search populates many basins at once
instead of converging toward one \ref{fig:sixlet-saga-zoom}, and it does so without additional
compute or restarts.  The difference is in what the search is
structured around.
 
The reason this works is a specific property of the Seidel
descriptors: their gradients share partial direction with the loss
gradient, sitting $3\times$ to $5\times$ above random projections at
matched dimensionality while remaining well short of full
collinearity.  If alignment were complete, the archive would collapse
into a proxy of scalar optimization.  If the descriptors were
decoupled from the loss, the search would waste iterations on
candidates with no refinement potential.  The $S_2$/$S_3$ pair sits
between these failure modes, and the extended analysis
(Supplementary~\ref{sec:supp_alignment}) shows that this property
holds across all five Seidel coefficients, not just the two we used.
 
One consequence is that solutions which are initially poor but
behaviorally distinct survive in the archive long enough to become
competitive.  The trajectory in ~\ref{sec:supp-refinement} illustrates
this: a $924\;\mu\mathrm{m}$ ancestor, stored only because its
$(S_2, S_3)$ cell was empty, eventually produces the run's best
result at $2.7\;\mu\mathrm{m}$ after refinement.  Fitness-ranked
methods discard that ancestor early, and the basin it leads to stays
hidden.
At matched budget on the sixlet, HyperLens produces 344~designs
below the $100\;\mu\mathrm{m}$ threshold versus~13 for the baseline,
and 99~geometrically distinct forms versus~16
(Table~\ref{tab:results_headline}).  These are structurally different
lens families, not minor perturbations of a shared parent.  A
practitioner can evaluate them in parallel rather than relying on
intuition to pick a single starting point.
 
One significant limitation is target f-number enforcement, discussed in
the supplementary (Table~\ref{tab:fnum_enforce}). We keep the f-number
target as a soft penalty and do not hard-enforce it, because enforcing it
lowered both diversity and overall fitness. The supporting experiments are
reported in the supplementary. Beyond this,  Our experiments in this paper make use of a few simplifications due to compute constraints and practicality. Firstly, We use a two-dimensional descriptor space: an archive with size $2048 \times 2048$ is sufficiently populated in current implementations, enabling healthy incumbent replacement rates. However, a three-dimensional archive with size $2048 \times 2048 \times 2048$ struggles to achieve similar optimizing behavior via replacements due to lower fill rates.  
Secondly, While $S_2$ and $S_3$ capture
characteristic aberrations in our systems, other components such as chromatic aberration are handled only through
the multi-wavelength RMS objective and not explicitly though the archive mechanism. A multi-wavelength aware implementation of this would enable solutions with sub-optimal fitness but superior chromatic balances to emerge. 
Thirdly, we constrain our experiments here to spherics. Extending to aspherics
or freeforms would require replacing the Seidel basis, most likely
with Zernike wavefront descriptors. And lastly, Manufacturing tolerances are
not modeled, the designs are starting points for further
engineering with vendor-specific constraints.  Additionally, Element count and cements are fixed, meaning that comparing
across topologies currently requires separate searches.
 
A single HyperLens run returns a structured, behaviorally indexed
library of refined starting points in under an hour on commodity
hardware.  For the exploration phase of a design project, where the
question is what forms exist before committing to one, that output
replaces days of manual iteration.

\section{Future work}
\label{sec:future_work}
 
\paragraph{Transdimensional search and Non-Sequential (NS) Models}
Making element count a search variable is the most direct next step.
Transdimensional methods~\cite{teh2025disccont} add and remove
elements during optimization. Because the Seidel descriptors are
system-level quantities, archive cells from different element counts can
be compared directly, making transdimensional moves a natural outer loop
around the within-topology archive search.
Moreover, HL primarily uses the CPU for compute, Rays are traced in single-file per thread. NS ray-tracing engines can directly use HL to develop  non-conventional lens systems. Exploration in the behavior space rather than the parameter space, enables the use of multiple different ray-surface interactions (ray-splitting, total-internal reflection) to define a new class of lens design frameworks.
 
\paragraph{Richer descriptor spaces.}
Extending the descriptor space beyond two dimensions would let the
archive resolve finer optical distinctions. Chromatic aberration
measures, distortion coefficients, and field aberration
variation are all candidates. A four- or five-dimensional descriptor
space remains tractable with uniform grids.
 
\paragraph{Non-spherical surfaces.}
Extending the surface model to aspherics and freeforms is a separate but
complementary direction. The Seidel basis no longer applies in its
standard form for non-spherical geometries, but wavefront-based
descriptors (e.g., Zernike decompositions of the exit-pupil OPD) offer a
physically grounded alternative that remains differentiable.


\bibliographystyle{templates/acmart/acmart}
\bibliography{bibliography}

\begin{figure*}
    \centering
    \includegraphics[width=\linewidth]{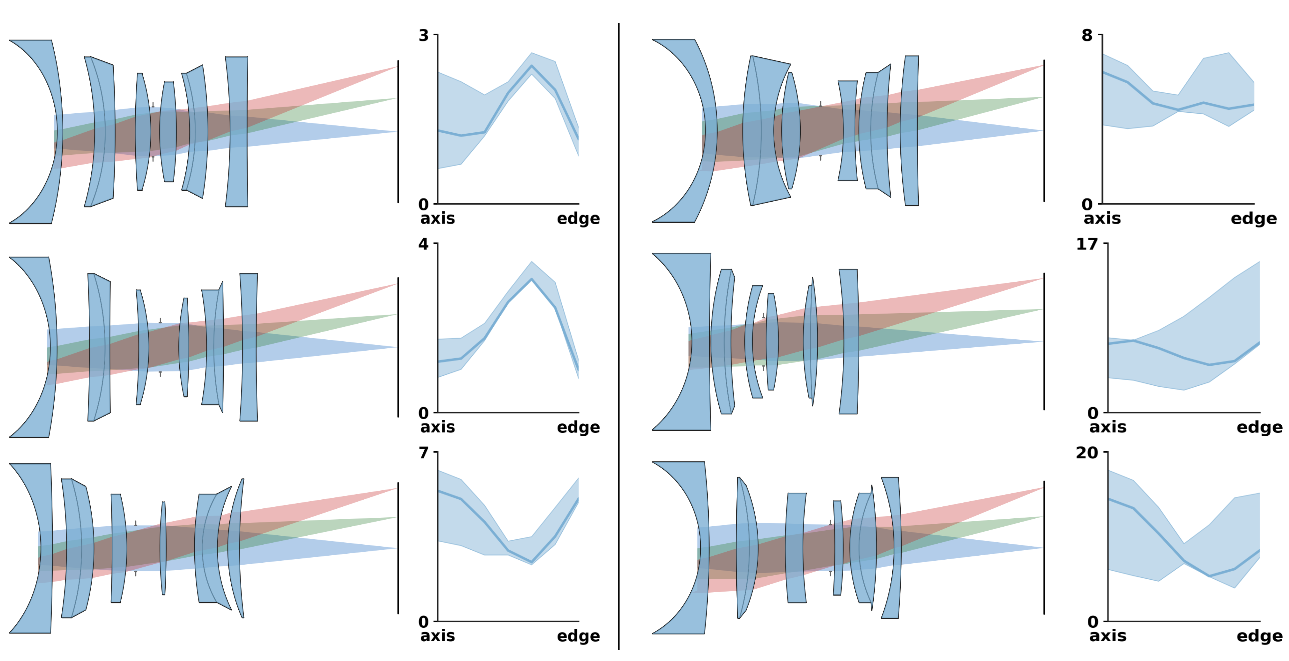}
    \caption{Six octuplet designs from the archive hull. Left: lens
cross-section with ray bundles at $\lambda_F$, $\lambda_d$,
$\lambda_C$. Right: RMS spot size across field, axis to edge
(shaded band: polychromatic spread, y-axis per panel in \textmu m ).}

    \label{fig:octuplet_families}
\end{figure*}

\begin{figure}[t]
    \centering
    \includegraphics[width=\linewidth]{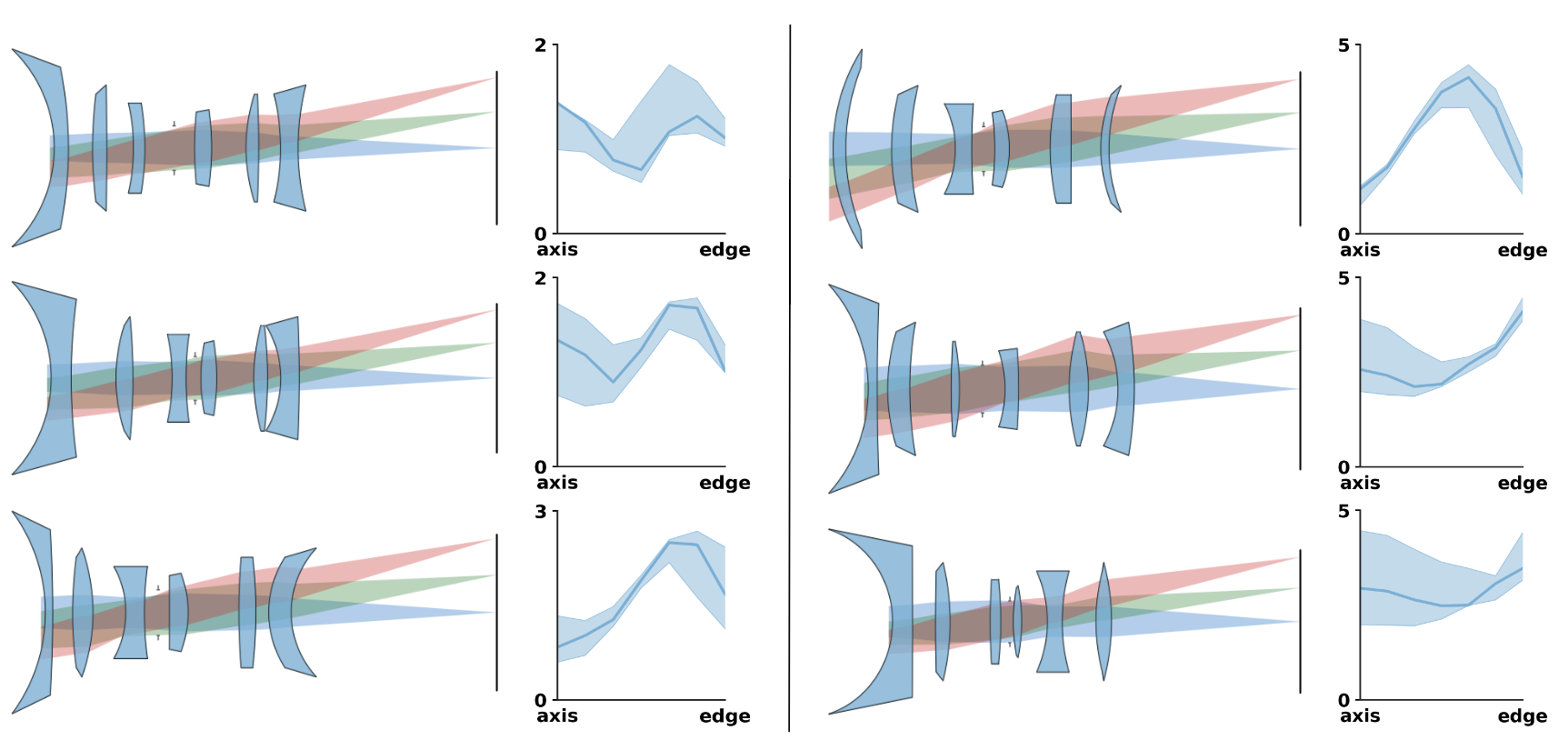}
    \vspace{-4pt}
    \caption{Six sixlet designs from the archive hull. Left: cross-section with
    ray bundles at $\lambda_F$, $\lambda_d$, $\lambda_C$. Right: RMS spot vs.\
    field, axis to edge (band: polychromatic spread, per-panel y-axis in
    \textmu m). The six are geometrically distinct and span a wider performance
    range than the SA + GA baseline hull.}
    \label{fig:sixlet_families}
\end{figure}

\begin{figure}[t]
    \centering
    \includegraphics[width=\linewidth]{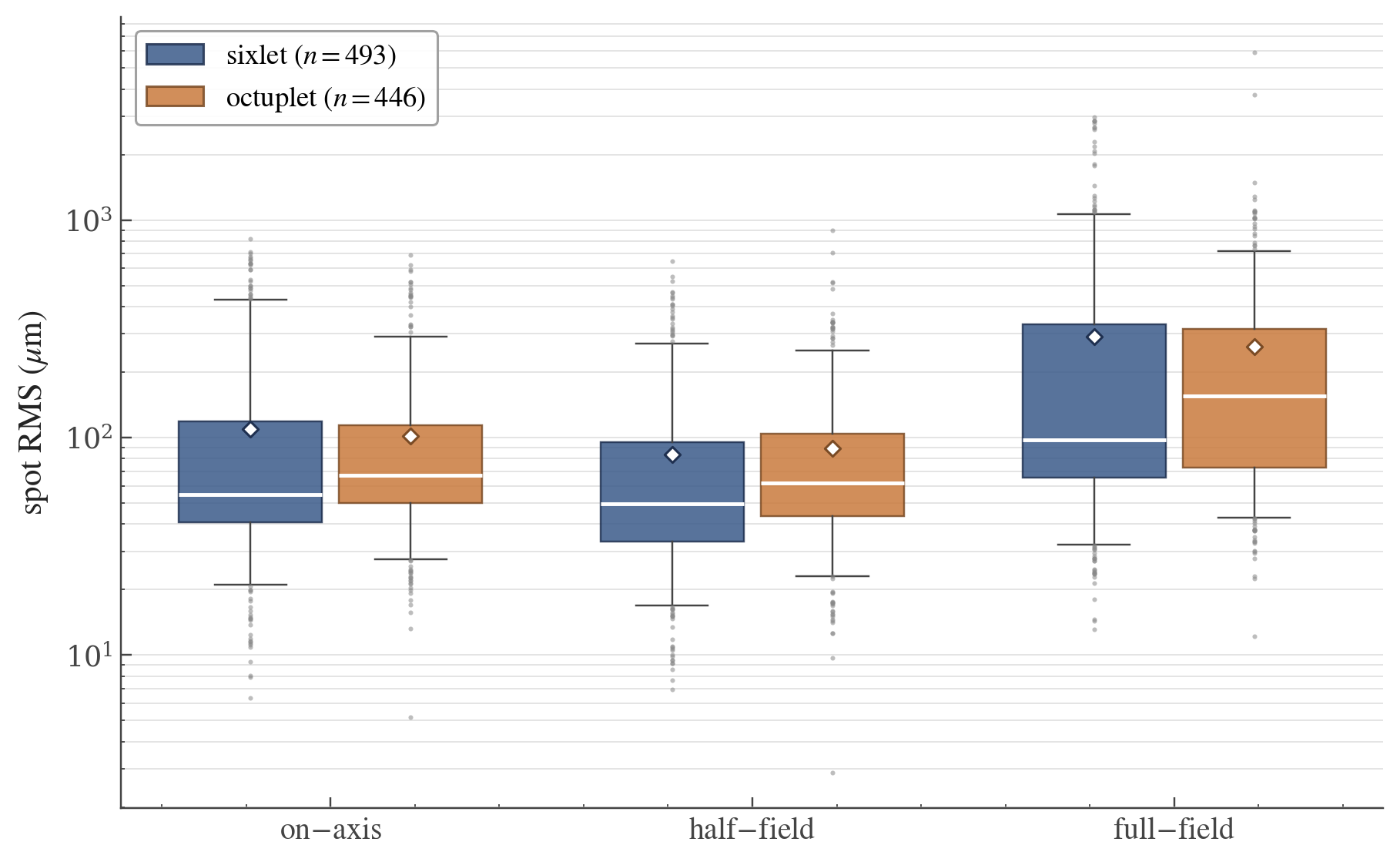}
    \vspace{-4pt}
    \caption{Sample HyperLens run: polychromatic spot-RMS distribution at three
    field points across the sixlet and octuplet topologies (80000 iterations,
    $\sim$40\,min on current setup).}
    \label{fig:champion-whisker}
\end{figure}

\begin{figure}[t]
    \centering
    \includegraphics[width=\linewidth]{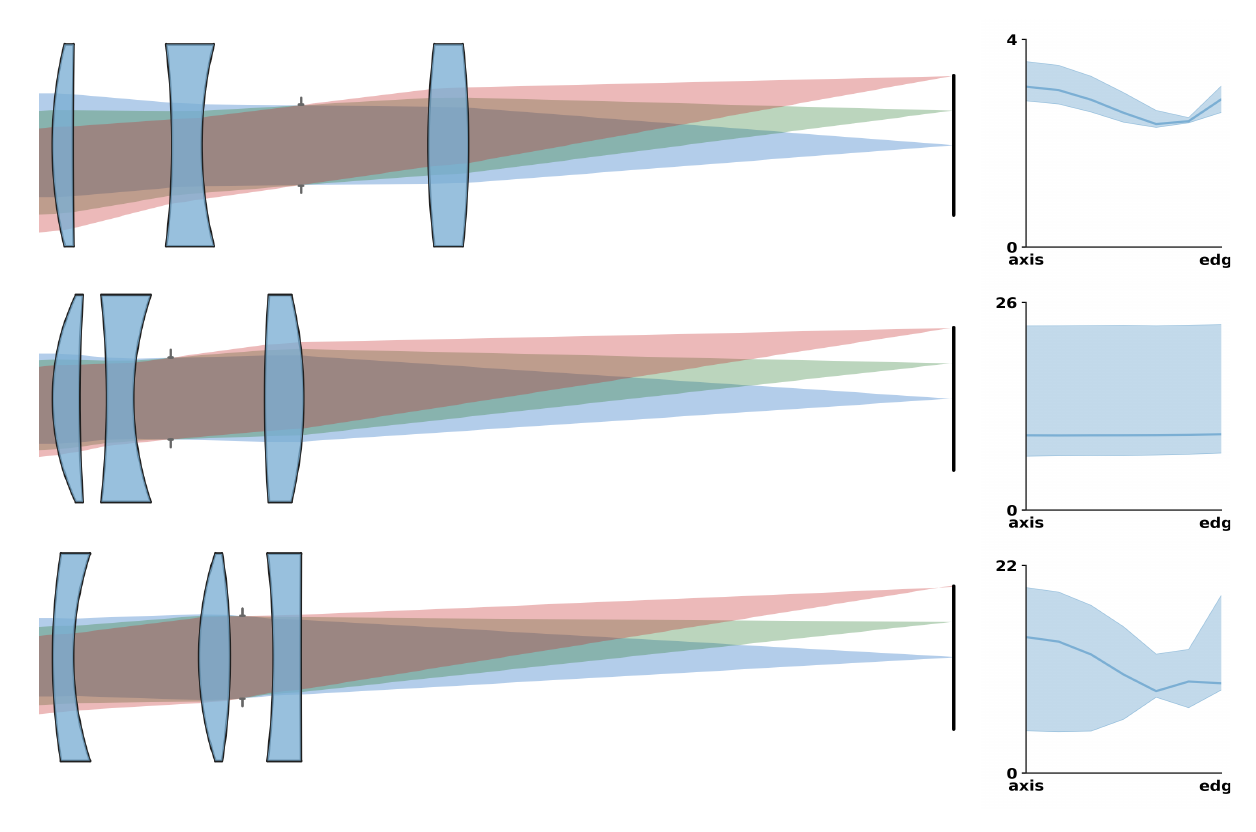}
    \vspace{-4pt}
    \caption{\textbf{Three triplet designs and their chromatic stability}
    (axis~$\rightarrow$~edge). Ribbons show min/max across wavelengths, bold
    line the per-field median. Refined RMS at 587\,nm: 2.5, 13.1, 12.1~\textmu m
    respectively. More stable designs sit closer to a classical Cooke triplet.}
    \label{fig:triplets_diverse}
\end{figure}

\clearpage

\appendixpageoff
\appendixtitleoff
\renewcommand{\appendixtocname}{Supplementary material}
\begin{appendices}
\crefalias{section}{supp}
\normalsize

\include{\jobname-support}
\end{appendices}
\end{document}